\documentclass[
 aip,
 amsmath,amssymb,
 reprint,%
]{revtex4-2}

\usepackage{graphicx}
\usepackage{dcolumn}
\usepackage{bm}
\usepackage[english]{babel}
\usepackage[utf8]{inputenc}
\usepackage[T2A]{fontenc}
\usepackage{mathptmx}
\usepackage{etoolbox}
\usepackage{xcolor}
\makeatletter
\def\@email#1#2{%
 \endgroup
 \patchcmd{\titleblock@produce}
  {\frontmatter@RRAPformat}
  {\frontmatter@RRAPformat{\produce@RRAP{*#1\href{mailto:#2}{#2}}}\frontmatter@RRAPformat}
  {}{}
}%
\makeatother

\begin{document}
\preprint{AIP/123-QED}

\title[]{THz pulse shaping in tunable GaAs-based Fabry-Perot resonator}
\author{Ilya A. Novikov}
\author{Maxim A. Kiryanov}
\author{Vladimir I. Stadnichuk}
\author{Tatyana V. Dolgova}
\author{Andrey A. Fedyanin*}
\email{fedyanin@nanolab.phys.msu.ru}
\affiliation{Faculty of Physics, Lomonosov Moscow State University, 119991 Moscow, Russia}

\date{\today}

\begin{abstract}

The reshaping of the terahertz (THz) pulse profile into a trapezoidal shape is observed in photoexcited thin GaAs slab. The observed waveform modification is attributed to the change of Fabry-Perot interference conditions upon laser-induced generation of free carriers inside the semiconductors. The wafer thickness is shown to affect the type of transformation imparted on the field of the incident THz pulse. It undergoes waveform reshaping in the thinner wafer and spectral transformation in the thicker one. The obtained results expands the capabilities of THz pulse shaping and may find applications in THz communications, spectroscopy and coherent control.

\end{abstract}

\maketitle

\section{Introduction}
Over the past two decades, terahertz (THz) photonics has advanced substantially, driven by the prospects of using THz radiation in 6G communications~\cite{THz_6G_communications,THz_6G_com_2}, medicine~\cite{THz_medical_rev2019, THz_medical_rev2023} and pharmacology~\cite{THz_pharmacology}, security~\cite{Federici_THz_security} and non-destructive testing~\cite{THz_non-destructive_testing} as well as in fundamental research~\cite{THz-TDS_Rev2023}. New high-intensity THz sources with peak field amplitudes exceeding 1~MV/cm~\cite{APL_1MV_cm_field}, 10~MV/cm~\cite{Shalaby_83_mV_cm_field} and even 100~MV/cm~\cite{260MV_cm_THz_peak_field} along with sensitive broadband THz detectors~\cite{Sensitive_broadband_THz_detector} have been developed, while passive THz photonic components such as lenses, mirrors, and polarizers have reached the commercial market~\cite{THz_Thorlabs,SwissTHz}. Today the endeavours of the researchers shifted towards the development of reconfigurable THz elements and active control of THz radiation. The latter implies real‑time, dynamic, reversible, and pre‑designed changes to the characteristics of THz waves~\cite{Metasurf_manip_THz_waves}.
Apart from the modulation of the amplitude, phase and polarization of THz field, some tasks require tailoring its temporal profile and spectrum. Indeed, properly shaped THz pulses allow one to induce nonlinear effects in solids~\cite{NonlinearTHzPhot}, coherently control the orientation and alignment of molecules~\cite{Peller_coherent_control_2020, Rohrbach_mol_alignment}, photochemical reactions~\cite{SALEN20191}, and spin waves~\cite{Schlauderer_spin_switching} as well as to encode the information into a sequence of THz pulses~\cite{Nkeck_pulse_train_coding}.

Existing methods of THz pulse shaping can be roughly divided into two groups: shaping at the generation stage and post-generation shaping. The former group relies on shaping the optical pump pulse that drives THz generation in a nonlinear optical crystal~\cite{Ahn_THz_through_optical_pulse_shaping,Herter_integrated_THz_shaping}. Conventional dispersive optical elements, such as gratings, prisms, spatial light modulators and phase masks are used for this purpose~\cite{Weiner_opt_shaping}. These methods often depend on the particular THz generation scheme, with their performance limited by the achievable THz peak field, optical-to-THz conversion efficiency, damage thresholds and operating limits of the optical pulse-shaping components.  In contrast, post-generation THz pulse shaping relies on the direct manipulation of an already generated THz field using diffractive phase masks~\cite{Veli_diffr_surfaces}, metamaterials~\cite{Metamaterial_based_sp_shaping_2014, Jung_Reconf_THz_metamaterial_2022}, random phase media~\cite{RPM_shaping}, integrated photonic circuits~\cite{Xie_THz_differentiator_2020,THz_differentiator_integrated2024} and photoexcited semiconductor wafers~\cite{Shalaby_PE_THz_shaping_2015}. The latter may serve as versatile platform for active, efficient, contactless and ultrafast THz waveform shaping.

Photoexcitation of a semiconductor with above-bandgap photons generates a gas of Coulomb-interacting electrons and holes within the absorption region. The gas of free carriers, especially at high densities, strongly reflects the incident THz radiation~\cite{Beard_opt_pump_thz_probe_2001}, which can be used to control the transmitted and reflected THz fields. If the carrier-generating pump pulse arrives before the THz pulse, the transmitted field is substantially attenuated, whereas the reflected field is increased~\cite{Degert_OE_Photoexcited_transm_reflect}. With spatially patterned photoexcitation, this approach allows to generate a sequence of reflected pulses from a single THz pulse~\cite{Gingras_pulse_shaping2017}. Adjusting the pump–THz delay additionally allows the trailing part of the THz pulse to be selectively attenuated, thereby modifying the waveform of the transmitted THz field~\cite{Shalaby_PE_THz_shaping_2015,gorelov_unipolar_2025}.
However, these approaches offer only limited control over the THz waveform.



We have previously shown that interference effects in photoexcited optically thick GaAs wafer can broaden the range of attainable waveforms of the transmitted THz field. This paper is the extension of the previous work. It is shown that in optically thin GaAs wafer the laser-induced generation of free carriers change the interference between the directly transmitted and twice internally reflected pulses, i.e. Fabry-Perot interference. The modification of either spectral or temporal profile of the transmitted THz field is observed depending on the thickness of the wafer. For a thinner wafer, the Gaussian-envelope cosine profile of the transmitted THz pulse is transformed into a trapezoidal one upon photoexcitation. For a thicker wafer, photoexcitation suppresses the spectral peak of the transmitted field, splitting its spectrum into two frequency bands.

\section{Experiment}
The measurements were carried out in time-resolved optical pump/THz probe scheme. The initial pulse from a regeneratively amplified Ti:sapphire laser with a central wavelength of 800 nm, a pulse duration of 100 fs, and a repetition rate of 1 kHz was split into three beams: one for THz generation, one for THz detection, and one serving as the optical pump. P-polarized THz pulses with frequencies within the range of 0.1-1.25~THz were generated by optical rectification in 0.5-mm-thick ZnTe crystal. The generated THz field was then focused onto the sample surface at an angle of 30$^\circ$, forming an elliptical $6 \times 4$ mm spot. The transmitted THz field was detected via electro-optical sampling in 1-mm-thick ZnTe crystal. The rear surface of the sample was illuminated by a normally incident optical pump pulse with a beam diameter of 9 mm. Within the illuminated region inside the sample, an electron–hole plasma layer with a thickness of approximately 1 $\mu m$ was generated. The pump pulse fluence was adjusted using a half-wave plate and a Glan–Taylor polarizer. The optical pump pulse arrived at the sample 10 ps before the THz probe pulse. Rectangular $10 \times 10$ mm plates made of semi-insulating GaAs with thicknesses of 60 and 100 $\mu m$ were used as samples. They were cut from a 450-$\mu m$-thick GaAs wafer, mechanically ground to the desired thicknesses, and glued to a frame.

\begin{figure}[ht]
    \centering
    \includegraphics[width=0.95\linewidth]{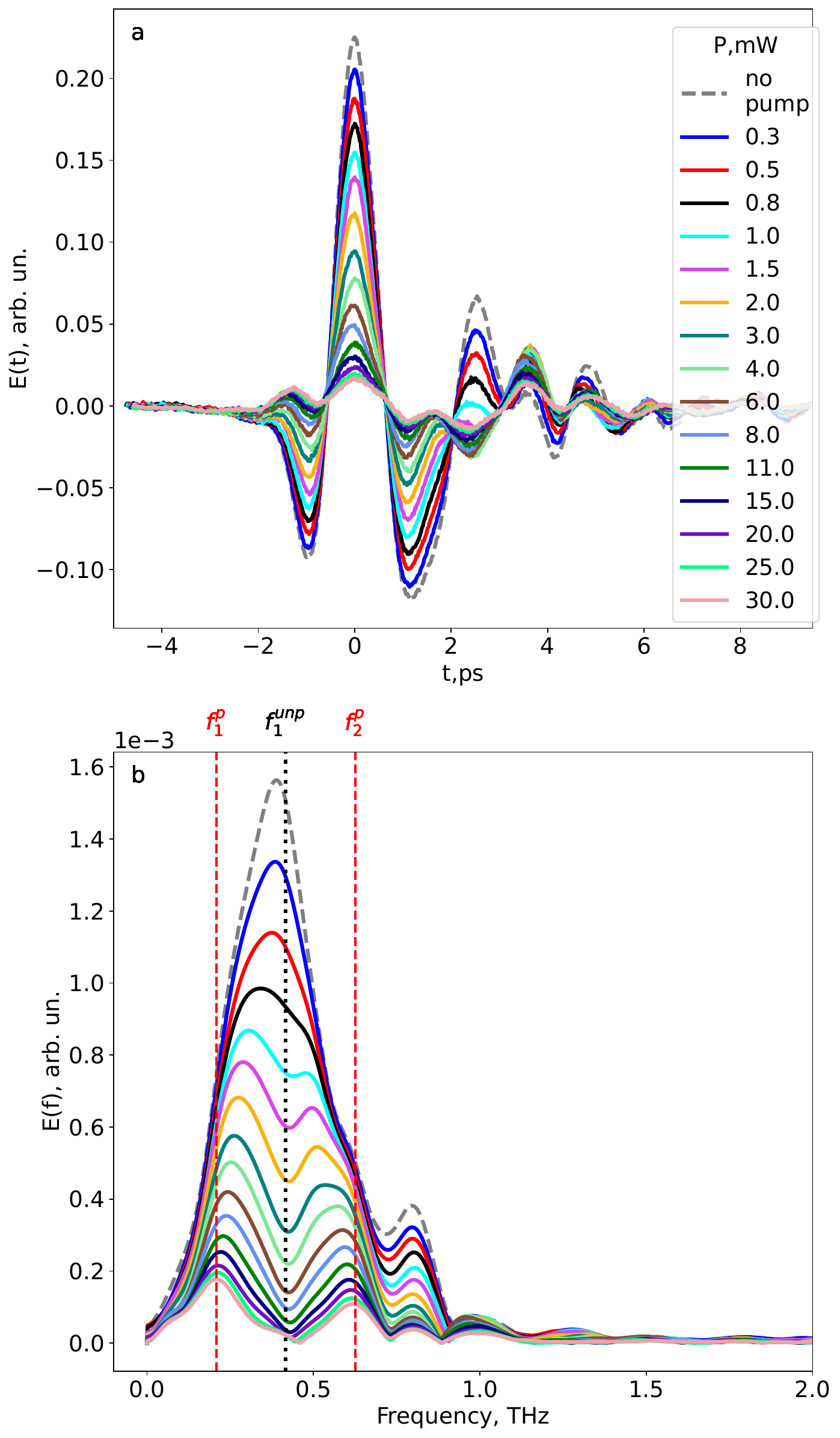}
    \caption{The temporal profiles (a) and spectra (b) of THz fields transmitted through the photoexcited 100-mkm-thick GaAs plate for various optical pump powers. Vertical lines indicate spectral positions of m-order Fabry-Perot resonances in unpumped and photoexcited plates.}
    \label{PD_GaAs_100mkm}
\end{figure}

The electric fields of THz pulses transmitted through the 100-$\mu m$-thick GaAs plate with the illuminated rear surface are shown in Fig.~\ref{PD_GaAs_100mkm}a for various illumination fluences. The corresponding spectra are shown in Fig.~\ref{PD_GaAs_100mkm}b. 

When there is no optical pump, the transmitted THz field exhibits a complex temporal waveform. Three peaks centered at 0, 2.4 and 4.8 ps time delays are observed. The first peak is associated with the THz pulse transmitted directly through the GaAs plate, while the second and third peaks correspond to THz echoes emerging after two and four internal reflections at the sample surfaces, respectively. The higher orders of internally reflected THz fields are indistinguishable from the background. Following the terminology introduced in Ref.~\cite{}, we refer to the directly transmitted pulse as ``the main pulse'' and the twice internally reflected pulse as ``the satellite''. The incident THz pulse, i.e main part without long oscillating part, has a duration of around 4 ps and is slightly broadened by dispersion in the plate. Hence, for the 100-$\mu m$-thick plate, the main pulse’s trailing edge overlaps with the satellite’s front edge, broadening the dip at 1.5-ps delay.

Upon photo-excitation, the amplitude of transmitted THz field decreases rapidly with fluence. It is explained by the increasing reflection of THz radiation from the electron–hole plasma as its density gets higher. Laser-induced reversal of the electric field sign is observed for the satellite pulse. The physical mechanism beneath it was thoroughly studied earlier. Still, it has very little effect on the overall waveform due to the weak overlap between the main and satellite pulses. The spectrum of the transmitted THz field exhibits more interesting changes. Optical pumping preferentially suppresses spectral components within the transmission peak of the unpumped GaAs plate $(f^{unp}_1 = 0.4 \:\: THz)$, revealing two bands centered at $f^{p}_1 = 0.21 \:\: THz$ and $ f^{p}_2 = 0.63 \:\: THz$. Both bands have similar width ($\sim 0.18 \: THz$) and slightly different peak transmission. They become distinguishable at 10~$\mu J/cm^2$ photoexcitation fluence. A further increase in the fluence makes bands more pronounced.

\begin{figure}[ht]
    \centering
    \includegraphics[width=0.95\linewidth]{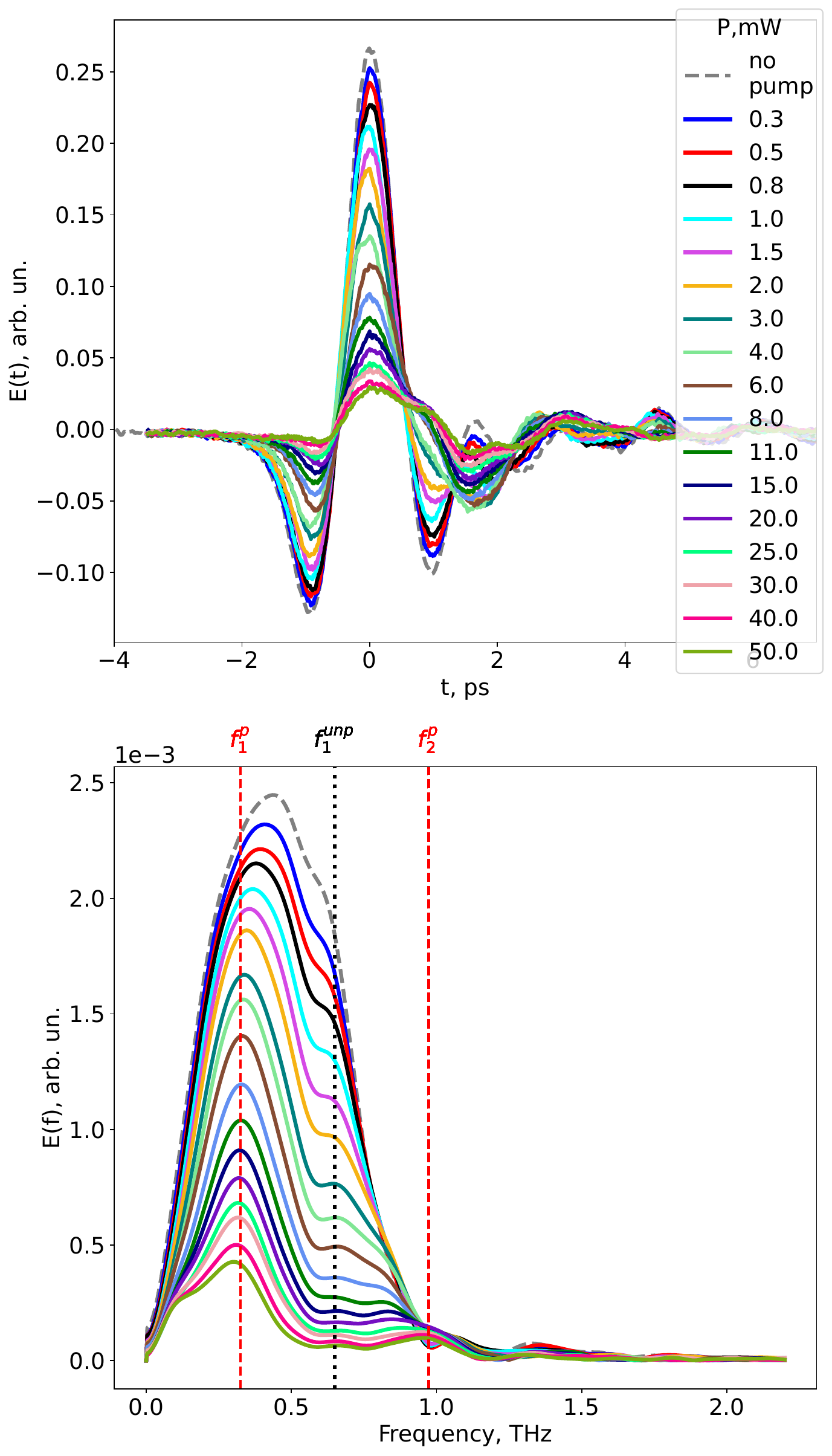}
    \caption{The temporal profiles (a) and spectra (b) of THz fields transmitted through the photoexcited 60-mkm-thick GaAs plate for various optical pump powers. Vertical lines indicate spectral positions of m-order Fabry-Perot resonances in unpumped and photoexcited plates. }
    \label{PD_GaAs_60mkm}
\end{figure}

A different picture is observed for thinner, \mbox{60-$\mu m$-thick}, photoexcited GaAs plate. The electric fields, $E(t)$, of transmitted THz pulses are shown in Fig.~\ref{PD_GaAs_60mkm} along with the spectra for various photo-excitation fluences. 
For this plate, the overlap between main and satellite pulse is higher: the trailing edge of the former overlaps with the main part of the latter. Laser-induced reversal of the satellite field now significantly affects the transmitted THz waveform, transforming its initial profile, described by a Gaussian function multiplied by a cosine, into a nearly trapezoidal shape. At higher fluences, the transmitted THz pulse becomes unipolar. Meanwhile, the spectral changes are much less pronounced. As before, optical pumping suppresses spectral components around the transmission maximum of the unpumped GaAs plate, but in this case reveals only one frequency band with central frequency of 0.34~THz. The assumption is that the second band persists but lies outside the spectral range of the THz radiation generated in our experimental setup.

\section{Discussion}
The physical mechanism beneath the modification of both the profile and spectrum of transmitted THz field upon photo-excitation in both plates is the laser-induced change in the conditions for Fabry-Perot interference and attributed resonance. Fabry-Perot resonance arises from constructive interference between the directly transmitted and twice internally reflected pulses, i.e. the main and satellite, at a specific frequency, where the following condition is fulfilled:
\begin{equation}
    \Delta \phi_{m-s} = \frac{2\pi f}{c} 2nd = 2\pi m \Rightarrow f^{unp}_m = \frac{mc}{2nd},
    \label{FP_unp}
\end{equation}
where $\phi_{m-s}$ - is a phase shift between main and satellite pulse, $n$ is GaAs refractive index(3.59 at 1~THz), $d$ is a plate thickness, $m=1,2,\ldots$ is an order of the resonance. The laser-induced reversal of the satellite field introduces an additional phase shift $\pi$. Now the condition for Fabry-Perot resonance looks as follows:
\begin{equation}
    \Delta \phi^{p}_{m-s} = \frac{2\pi f}{c} 2nd + \pi = 2\pi m \Rightarrow f^{p}_m  = \frac{(2m-1)c}{4nd}
    \label{FP_pump}
\end{equation}
The constructive interference between the main and satellite pulses now takes place at another frequency. At the resonance frequency, the transmittance reaches its maximum, the reflectance -- minimum.  Off resonance, the reflectance increases substantially. Attenuation in the plasma layer should be considered as well: it reduces peak transmittance but leaves spectral positions of transmission peaks unchanged.

Equations (\ref{FP_unp}) and (\ref{FP_pump}) allow to calculate the spectral positions of the Fabry-Perot resonances with and without the photoexcitation. According to the equations, in the absence of photoexcitation, Fabry-Perot resonances are expected at 0.42~THz and 0.68~THz for 100~$\mu m$- and 60~$\mu m$-thick GaAs plates, respectively. Photoexcitation shifts the resonance frequencies, bringing the next order of resonance into the spectral range of the THz radiation generated in the experimental setup. For the photoexcited 100-$\mu m$-thick GaAs plate, the two lowest-frequency resonances are expected at 0.21~THz and 0.63~THz, whereas those for the 60-$\mu m$-thick GaAs plate are expected at 0.34~THz and 1.05~THz, resspectively. The higher-order resonance for the latter plate is less pronounced because it lies near the upper spectral edge of the generated THz radiation.
The observed spectral features (see Fig.~{1},Fig.~{2}) lie close to the calculated resonance frequencies. The small differences are attributed to the deviations of the actual plate thicknesses from the values used in calculations.

The same effect, laser-induced modification of Fabry-Perot interference, lies beneath the temporal and spectral shaping in both cases. However, it reveals itself differently depending on the thickness of the studied plate. For the thicker plate, the spectrum of the transmitted THz field is modified stronger than the waveform, whereas for the thinner plate, the waveform modification is more pronounced. In this sense, \mbox{60-$\mu m$-thick} GaAs plate can serve as an optically tunable THz pulse shaper whereas \mbox{100-$\mu m$-thick} GaAs plate acts as reconfigurable THz filter. A further advantage of these devices is the ease of their fabrication. Both plates were fabricated by mechanical grinding to the required thicknesses. No additional surface processing such as lithographic patterning, etching, or thin-film deposition was involved.


The main mechanism of attenuation of the transmitted THz field is reflection from the photoexcited layer. In our experiment, the maximal photogenerated carrier concentration, estimated using Eq. (3) from Ref.~\cite{shi_ultrafast_2008} at 50 mW optical pump power, is $7\cdot10^{18}\:cm^{-3}$. The corresponding real and imaginary parts of the dielectric permittivity in the Drude model($\omega_p/2 \pi = 90~THz, \gamma = 4 ~THz$) are approximately -500 and 5000 estimated at the peak frequency (0.4~THz) of the generated THz field spectrum. For this $\varepsilon$ values, the power reflection coefficient, R, of the homogeneous photocarrier layer is 0.87. It means that not all of the incident THz field is suppressed, a small part passes through (See Fig.~\ref{PD_GaAs_60mkm}, green curve). To supress the transmission even further, one has to increase the conductivity of photoexcited layer by genererating more electron-hole pairs with higher pump fluence.

In conclusion, a modification of either the spectral or the temporal profile of the transmitted THz field is observed in photoexcited thin GaAs plates. In the 60-$\mu m$-thick plate, the transmitted THz pulse with a Gaussian-envelope cosine profile acquires a trapezoidal profile upon photoexcitation. In the 100-$\mu m$-thick plate, photoexcitation splits the spectrum of the transmitted THz field into two frequency bands. Both effects arise primarily from the change of the Fabry–Perot interference conditions upon laser-induced generation of free carriers in the plates. Although the mechanism is the same, it manifests itself differently depending on the plate thickness. The suggested approach expands the capabilities of terahertz waveform reshaping and can potentially be used in terahertz communications, spectroscopy and imaging as well as in coherent control tasks.

The work was financially supported by grant of the Russian Science Foundation (No.~25-72-00069). Equipment provided by the MSU development programme was used in the experiment.

\bibliography{ref}

@article{APL_1MV_cm_field,
    author = {Hirori, H. and Doi, A. and Blanchard, F. and Tanaka, K.},
    title = {Single-cycle terahertz pulses with amplitudes exceeding 1 MV/cm generated by optical rectification in LiNbO3},
    journal = {Appl. Phys. Lett.},
    volume = {98},
    pages = {091106},
    year = {2011},
    doi = {10.1063/1.3560062}
}

@article{Shalaby_83_mV_cm_field,
	author = {Shalaby, Mostafa and Hauri, Christoph P.},
	journal = {Nat. Commun.},
	number = {1},
	pages = {5976},
	title = {Demonstration of a low-frequency three-dimensional terahertz bullet with extreme brightness},
	volume = {6},
	year = {2015}
}

@article{260MV_cm_THz_peak_field,
	author = {Kim, Hyeongmun and Kang, Chul and Jang, Dogeun and Roh, Yulan and Lee, Sang Hwa and Lee, Joong Wook and Sung, Jae Hee and Lee, Seong Ku and Kim, Ki-Yong},
	journal = {Light Sci. Appl.},
	pages = {118},
	title = {Ionizing terahertz waves with 260 MV/cm from scalable optical rectification},
	volume = {13},
	year = {2024}}

@article{Sensitive_broadband_THz_detector,
	author = {Yardimci, Nezih Tolga and Jarrahi, Mona},
	journal = {Sci. Rep.},
	pages = {42667},
	title = {High Sensitivity Terahertz Detection through Large-Area Plasmonic Nano-Antenna Arrays},
	volume = {7},
	year = {2017}}

@misc{THz_Thorlabs,
    note = "https://www.thorlabs.com/hyper-hemispherical-hrfz-si-thz-lens?tabName=Overview"
}

@misc{SwissTHz,
    note = "https://www.swissterahertz.com/products/thz-lenses/"
}

@article{Veli_diffr_surfaces,
author = {Veli, Muhammed and Mengu, Deniz and Yardimci, Nezih T. and Luo, Yi and Li, Jingxi and Rivenson, Yair and Jarrahi, Mona and Ozcan, Aydogan},
journal = {Nat. Commun.},
pages = {37},
title = {Terahertz pulse shaping using diffractive surfaces},
volume = {12},
year = {2021}
}

@article{Metasurf_manip_THz_waves,
title = {Metasurfaces for manipulating terahertz waves},
journal = {Light: Adv. Manuf.},
volume = {2},
pages = {148},
year = {2021},
doi = {https://doi.org/10.37188/lam.2021.010},	
author = {Xiaofei Zang and Bingshuang Yao and Lin Chen and Jingya Xie and Xuguang Guo and Alexei V. Balakin and Alexander P. Shkurinov and Songlin Zhuang},
}

@article{NonlinearTHzPhot,
  title = {Subcycle Terahertz Nonlinear Optics},
  author = {Chai, Xin and Ropagnol, Xavier and Raeis-Zadeh, S. Mohsen and Reid, Matthew and Safavi-Naeini, Safieddin and Ozaki, Tsuneyuki},
  journal = {Phys. Rev. Lett.},
  volume = {121},
  pages = {143901},
  year = {2018},
  doi = {10.1103/PhysRevLett.121.143901}
}

@article{Rohrbach_mol_alignment,
author = {David Rohrbach and Lukas Be\'{e}ry and Seyyed Jabbar Mousavi and Hans-Martin Frey and Bong Joo Kang and Elnaz Zyaee and Zhinan Zeng and Thomas Feurer},
journal = {Opt. Express},
pages = {3315},
title = {THz-induced gas alignment in dispersionless field enhancing waveguides},
volume = {33},
year = {2025},
doi = {10.1364/OE.543482}
}

@article{SALEN20191,
title = {Matter manipulation with extreme terahertz light: Progress in the enabling THz technology},
journal = {Phys. Rep.},
volume = {836-837},
pages = {1},
year = {2019},
doi = {https://doi.org/10.1016/j.physrep.2019.09.002},
author = {Peter Salén and Martina Basini and Stefano Bonetti and János Hebling and Mikhail Krasilnikov and Alexey Y. Nikitin and Georgii Shamuilov and Zoltán Tibai and Vitali Zhaunerchyk and Vitaliy Goryashko}
}

@article{Peller_coherent_control_2020,
	author = {Peller, Dominik and Kastner, Lukas Z. and Buchner, Thomas and Roelcke, Carmen and Albrecht, Florian and Moll, Nikolaj and Huber, Rupert and Repp, Jascha},
	journal = {Nature},
	pages = {58},
	title = {Sub-cycle atomic-scale forces coherently control a single-molecule switch},
	volume = {585},
	year = {2020}}

@article{Schlauderer_spin_switching,
	author = {Schlauderer, S. and Lange, C. and Baierl, S. and Ebnet, T. and Schmid, C. P. and Valovcin, D. C. and Zvezdin, A. K. and Kimel, A. V. and Mikhaylovskiy, R. V. and Huber, R.},
	journal = {Nature},
	pages = {383},
	title = {Temporal and spectral fingerprints of ultrafast all-coherent spin switching},
	volume = {569},
	year = {2019}}

@article{Nkeck_pulse_train_coding,
    author = {Nkeck, Joel Edouard and Béliveau, Louis-Philip and Ropagnol, Xavier and Deslandes, Dominic and Morris, Denis and Blanchard, François},
    title = {Parallel generation and coding of a terahertz pulse train},
    journal = {APL Photonics},
    volume = {7},
    pages = {126105},
    year = {2022},
    doi = {10.1063/5.0123697}
}

@article{Ahn_THz_through_optical_pulse_shaping,
author = {J. Ahn and A. V. Efimov and R. D. Averitt and A. J. Taylor},
journal = {Opt. Express},
pages = {2486--2496},
title = {Terahertz waveform synthesis via optical rectification of shaped ultrafast laser pulses},
volume = {11},
year = {2003},
doi = {10.1364/OE.11.002486}
}

@article{Herter_integrated_THz_shaping,
	author = {Herter, Alexa and Shams-Ansari, Amirhassan and Settembrini, Francesca Fabiana and Warner, Hana K. and Faist, J{\'e}r{\^o}me and Lon{\v c}ar, Marko and Benea-Chelmus, Ileana-Cristina},
	journal = {Nat. Commun.},
	pages = {11},
	title = {Terahertz waveform synthesis in integrated thin-film lithium niobate platform},
	volume = {14},
	year = {2023}}

@article{Weiner_opt_shaping,
title = {Ultrafast optical pulse shaping: A tutorial review},
journal = {Opt. Commun.},
volume = {284},
pages = {3669},
year = {2011},
doi = {https://doi.org/10.1016/j.optcom.2011.03.084},
author = {Andrew M. Weiner}
}

@article{Shalaby_PE_THz_shaping_2015,
    author = {Shalaby, Mostafa and Peccianti, Marco and Cooke, David G. and Hauri, Christoph P. and Morandotti, Roberto},
    title = {Temporal and spectral shaping of broadband terahertz pulses in a photoexcited semiconductor},
    journal = {Appl. Phys. Lett.},
    volume = {106},
    pages = {051110},
    year = {2015},
    doi = {10.1063/1.4907635}
}

@article{Beard_opt_pump_thz_probe_2001,
    author = {Beard, Matthew C. and Turner, Gordon M. and Schmuttenmaer, Charles A.},
    title = {Subpicosecond carrier dynamics in low-temperature grown GaAs as measured by time-resolved terahertz spectroscopy},
    journal = {J. Appl. Phys.},
    volume = {90},
    number = {12},
    pages = {5915-},
    year = {2001},
    month = {12},
    doi = {10.1063/1.1416140},
}

@article{Gingras_pulse_shaping2017,
author = {Lauren Gingras and David G. Cooke},
journal = {Optica},
pages = {1416},
title = {Direct temporal shaping of terahertz light pulses},
volume = {4},
year = {2017},
doi = {10.1364/OPTICA.4.001416}
}

@article{gorelov_unipolar_2025,
  title = {Unipolar Fields Produced by Ultrafast Optical Gating of Terahertz Pulses},
  author = {Gorelov, S. D. and Novokovskaya, A. L. and Bodrov, S. B. and Sarafanova, M. V. and Bakunov, M. I.},
  year = 2025,
  month = jan,
  journal = {Appl. Phys. Lett.},
  volume = {126},
  number = {1},
  pages = {011104},
  issn = {0003-6951, 1077-3118},
  doi = {10.1063/5.0243002}
}

@article{Metamaterial_based_sp_shaping_2014,
    author = {Strikwerda, Andrew C. and Zalkovskij, Maksim and Lund Lorenzen, Dennis and Krabbe, Alexander and Lavrinenko, Andrei V. and Uhd Jepsen, Peter},
    title = {Metamaterial composite bandpass filter with an ultra-broadband rejection bandwidth of up to 240 terahertz},
    journal = {Appl. Phys. Lett.},
    volume = {104},
    pages = {191103},
    year = {2014},
    doi = {10.1063/1.4875795}
}

@article{Jung_Reconf_THz_metamaterial_2022,
	author = {Jung, Hyunseung and Jo, Hyunwoo and Lee, Wonwoo and Kang, Moon Sung and Lee, Hojin},
	journal = {ACS Photonics},
	month = {05},
	number = {5},
	pages = {1814},
	title = {Reconfigurable Molecularization of Terahertz Meta-Atoms},
	volume = {9},
	year = {2022}}

@article{RPM_shaping,
    author = {Cecconi, Vittorio and Kumar, Vivek and Bertolotti, Jacopo and Peters, Luke and Cutrona, Antonio and Olivieri, Luana and Pasquazi, Alessia and Totero Gongora, Juan Sebastian and Peccianti, Marco},
    title = {Terahertz Spatiotemporal Wave Synthesis in Random Systems},
    journal = {ACS Photonics},
    volume = {11},
    pages = {362},
    year = {2024},
    doi = {10.1021/acsphotonics.3c01671}
    }

@article{shi_ultrafast_2008,
  title = {Ultrafast High-Field Carrier Transport in {{GaAs}} Measured by Femtosecond Pump-Terahertz Probe Spectroscopy},
  author = {Shi, Yulei and Zhou, Qing-li and Zhang, Cunlin and Jin, Bin},
  year = 2008,
  month = sep,
  journal = {Appl. Phys. Lett.},
  volume = {93},
  number = {12},
  pages = {121115},
  issn = {0003-6951, 1077-3118},
  doi = {10.1063/1.2992067},
  langid = {english}
}

@ARTICLE{THz_6G_communications,
  author={Jiang, Wei and Zhou, Qiuheng and He, Jiguang and Habibi, Mohammad Asif and Melnyk, Sergiy and El-Absi, Mohammed and Han, Bin and Renzo, Marco Di and Schotten, Hans Dieter and Luo, Fa-Long and El-Bawab, Tarek S. and Juntti, Markku and Debbah, Mérouane and Leung, Victor C. M.},
  journal={IEEE Commun. Surv. Tutor.}, 
  title={Terahertz Communications and Sensing for 6G and Beyond: A Comprehensive Review}, 
  year={2024},
  volume={26},
  pages={2326},
  doi={10.1109/COMST.2024.3385908}}

@article{THz_medical_rev2019,
    author = {Yu, Liu and Hao, Liu and Meiqiong, Tang and Jiaoqi, Huang and Wei, Liu and Jinying, Dong and Xueping, Chen and Weiling, Fu and Yang, Zhang},
    title = {The medical application of terahertz technology in non-invasive detection of cells and tissues: opportunities and challenges},
    journal = {RSC Adv.},
    volume = {9},
    pages = {9354},
    year = {2019},
    doi = {10.1039/c8ra10605c}
}

@ARTICLE{THz_medical_rev2023,
  author={Gezimati, Mavis and Singh, Ghanshyam},
  journal={IEEE Access}, 
  title={Terahertz Imaging and Sensing for Healthcare: Current Status and Future Perspectives}, 
  year={2023},
  pages={18590},
  doi={10.1109/ACCESS.2023.3247196}}

@ARTICLE{THz_6G_com_2,
  author={Serghiou, Demos and Khalily, Mohsen and Brown, Tim W. C. and Tafazolli, Rahim},
  journal={IEEE Commun. Surv. Tutor.}, 
  title={Terahertz Channel Propagation Phenomena, Measurement Techniques and Modeling for 6G Wireless Communication Applications: A Survey, Open Challenges and Future Research Directions}, 
  year={2022},
  volume={24},
  pages={1957},
  doi={10.1109/COMST.2022.3205505}}

@article{THz_pharmacology,
author = {Zeitler, J. Axel and Taday, Philip F. and Newnham, David A. and Pepper, Michael and Gordon, Keith C. and Rades, Thomas},
title = {Terahertz pulsed spectroscopy and imaging in the pharmaceutical setting - a review},
journal = {J. Pharm. Pharmacol.},
volume = {59},
pages = {209},
doi = {https://doi.org/10.1211/jpp.59.2.0008},
year = {2007}
}

@article{Federici_THz_security,
doi = {10.1088/0268-1242/20/7/018},
year = {2005},
volume = {20},
pages = {S266},
author = {Federici, John F and Schulkin, Brian and Huang, Feng and Gary, Dale and Barat, Robert and Oliveira, Filipe and Zimdars, David},
title = {THz imaging and sensing for security applications—explosives, weapons and drugs},
journal = {Semicond. Sci. Technol.}
}

@Article{THz_non-destructive_testing,
AUTHOR = {Tao, Yu Heng and Fitzgerald, Anthony J. and Wallace, Vincent P.},
TITLE = {Non-Contact, Non-Destructive Testing in Various Industrial Sectors with Terahertz Technology},
JOURNAL = {Sensors},
VOLUME = {20},
YEAR = {2020},
DOI = {10.3390/s20030712}
}

@article{THz-TDS_Rev2023,
	author = {Koch, Martin and Mittleman, Daniel M. and Ornik, Jan and Castro-Camus, Enrique},
	journal = {Nat. Rev. Methods Primers},
	pages = {48},
	title = {Terahertz time-domain spectroscopy},
	volume = {3},
	year = {2023}}

@Article{THz_differentiator_integrated2024,
title = {All-silicon low-loss THz temporal differentiator based on microring waveguide resonator platform},
journal = {Light: Adv. Manuf.},
volume = {5},
pages = {168-177},
year = {2024},
doi = {https://doi.org/10.37188/lam.2024.017},	
author = {Yunjie Rui and Shuyu Zhou and Xuecou Tu and Xu Yan and Bingnan Yan and Chen Zhang and Ziyao Ye and Huilin Zhang and Jingya Xie and Qing-Yuan Zhao and La-Bao Zhang and Xiao-Qing Jia and Huabing Wang and Lin Kang and Jian Chen and Peiheng Wu}
}

@article{Xie_THz_differentiator_2020,
author = {Jingya Xie and Xi Zhu and Hongxiang Zhang and Xiaofei Zang and Lin Chen and Alexey V. Balakin and Alexander P. Shkurinov and Yiming Zhu},
journal = {Opt. Express},
pages = {7898},
title = {Terahertz-frequency temporal differentiator enabled by a high-Q resonator},
volume = {28},
year = {2020},
doi = {10.1364/OE.387775}
}

@article{Degert_OE_Photoexcited_transm_reflect,
author = {J. Degert and M. Tondusson and V. Freysz and E. Abraham and S. Kumar and E. Freysz},
journal = {Opt. Express},
pages = {18995},
title = {Ultrafast, broadband and tunable terahertz reflector and neutral density filter based on high resistivity silicon},
volume = {30},
year = {2022},
doi = {10.1364/OE.456012}
}

\end{document}